\documentclass{optica-article}

\journal{opticajournal} % for journals or Optica Open

\articletype{Research Article}

\usepackage{lineno}
\usepackage{float}
\usepackage{subfig}
\usepackage{hyperref}
\usepackage{textgreek}

\begin{document}

\title{Post-fabrication aging of fused-silica optical waveguides written with 1030-nm femtosecond pulses
}

\author{Jennifer R. Besner,\authormark{1} Melika Afshar,\authormark{1} Manuel F. Ferrer-Garcia,\authormark{1} Ravi Bhardwaj,\authormark{1} and Jeff S. Lundeen\authormark{1,*}}

\address{\authormark{1}Nexus for Quantum Technologies, Department of Physics, University of Ottawa, Ottawa, K1N 6N5, ON, Canada}

\email{\authormark{*}jlundeen@uottawa.ca} %% email address is required; see note below about the corresponding author designation

% use {asbstract*} to suppress the copyright line. Copyright information will be added in production

\begin{abstract*} The light scattered from a laser-written optical waveguide depends on both the guided power and the scattering properties of the laser-modified material. Here, we investigate the post-fabrication evolution of these quantities in waveguides inscribed in fused silica using 1030-nm femtosecond laser pulses. Continuous guiding structures were obtained for pulse energies between approximately 1.6 and 1.7 µJ. Over a 21-day monitoring period, the spatially averaged scattering signal recorded from above the waveguide decreased to 21\% and 9\% of its initial value after 7 and 14 days, respectively. The temporal evolution of the input-side scattering signal was described by a double-exponential decay, with characteristic timescales of approximately 14 and 218 hours. Despite this substantial reduction in the detected scattered light, the optical power measured at the output facet varied by only a few percent. These observations show that the temporal evolution of the detected scattering signal cannot, by itself, be used to establish changes in waveguide transmission.
\end{abstract*}

%%%%%%%%%%%%%%%%%%%%%%%%%%  body  %%%%%%%%%%%%%%%%%%%%%%%%%%

\section{Introduction}
\label{sec:Intro}

In recent decades, the need for miniaturized photonic devices has pushed towards the development of new fabrication techniques. Among these, Femtosecond Laser Machining (FLM) has emerged as a versatile technique for the development of precise three-dimensional devices~\cite{FLMIntPhotonicsDev}. This technique allows for the fabrication of optical elements by locally inducing material modifications with micro- or nanometer spatial resolution, through irradiation by laser pulses with durations ranging from a few to hundreds of femtoseconds\cite{DensityChangeWaveguideFusedSi}. Among transparent materials, fused silica is particularly well suited for FLM, as femtosecond-pulse irradiation leads to a permanent refractive-index increase that can guide light~\cite{nChangeWaveguideFusedSilica}. This feature has enabled the precise fabrication of waveguides, either by direct writing of a waveguide core or indirect writing of a cladding~\cite{DirectOrIndirect}. FLM waveguides are now widely employed in diverse applications, including single-photon generation~\cite{SinglePhotonGen}, manipulation of quantum states of light~\cite{QuantumStateManip}, and integrated detection systems~\cite{IntegDetection}. 

Although FLM offers remarkable control and versatility, the laser–material interaction can also introduce secondary effects that influence long-term device performance.  In fused silica, localized structural modifications induced by  femtosecond irradiation can generate mechanical stress that contributes to optical losses and birefringence, both of which can be alleviated by thermal annealing \cite{Bhardwaj2004}. Nevertheless,  temporal degradation of laser-written waveguides has been  reported in lithium niobate, where the stability of type-I  waveguides was found to depend on the inscription conditions and thermal treatment of the sample prior to  fabrication~\cite{StressInWaveguidesDissip}. These observations,  however, do not establish whether similar degradation occurs  spontaneously in fused silica.

Similarly, it has been reported that this mechanical stress can relax, leading to a performance reduction in the written waveguide over time~\cite{StressInWaveguidesDissip}. In addition, femtosecond irradiation can create electronic defect states, i.e., colour centers, that act as scattering or absorbing sites within the material~\cite{skuja2001laser,zoubir2005optical}.  While certain types of colour centres can be removed by thermal annealing, others persist depending on the annealing conditions~\cite{zoubir2005optical,Witcher2013}. 

Typically, FLM waveguides are inscribed using Ti:Sapphire laser sources operating near $\lambda = 800$ nm~\cite{Ti:SapphWG1,Ti:SapphWG2,Davis1996,Ti:SapphWG4}. However, such laser systems present several drawbacks, including high cost, a substantial laboratory footprint, and sensitivity to environmental perturbation~\cite{UofTokyoPaper}. Despite these key limitations, the use of alternative laser sources for waveguide writing has not been thoroughly explored. Among the unconventional sources, Ytterbium-doped Potassium Gadolinium Tungstate (Yb:KGW) lasers have been proposed as a viable substitute for Ti:Sapphire lasers due to their lower cost and greater operational stability ~\cite{UofTokyoPaper}. Yb:KGW laser systems typically operate in the $\lambda = 1020-1060$ nm spectral range, with pulse durations ranging from tens of femtoseconds to a few picoseconds. Depending on the amplifier or oscillator architecture, their repetition rates can span from the kilohertz to megahertz regime, while pulse energies may range from tens of nanojoules to several millijoules. Power fluctuations as low as 0.31\% (RMS) at maximum output power have been reported \cite{YB:KGW_Stability}. Such stability is particularly important for  nonlinear processes of order $N$, for which small relative 
intensity fluctuations are amplified by a factor of $N$. Previous attempts to fabricate FLM waveguides using Yb:KGW lasers in fused silica resulted in devices with high propagation loss, rendering them unsuitable for integrated photonics applications~\cite{Yb:KGWLossy}. This behaviour can be understood from the wavelength dependence of the nonlinear absorption process that initiates the modification in fused silica. Since the photon energy is lower at $\lambda=1030$nm than at $\lambda=800$nm, the transition from the valence band to the conduction band requires a higher-order multiphoton process. Consequently, the writing parameters for these two wavelengths cannot be directly transferred, so a new set of writing conditions must be optimized for Yb:KGW systems. 

Recently, Imai \textit{et al.} systematically investigated the processing regimes for waveguide formation and material ablation using 1030 nm femtosecond laser pulses~\cite{UofTokyoPaper}. Here, we build on this work by studying the optical response and temporal stability of waveguides written in fused silica with a Yb:KGW femtosecond laser source centred at 1030 nm. We first describe the fabrication procedure, including the optimization of the writing parameters. As part of this process, we examine how truncating the writing beam along one transverse direction allows us to control the aspect ratio of the focal intensity distribution. We then characterize the resulting structures through scattering measurements and analyze the spatial features of the guided output mode. Our measurements reveal a substantial decrease in the light scattered towards the top-view camera, accompanied by only a few percent change in the output power. These observations highlight the importance of characterizing the post-fabrication evolution of FLM waveguides. 

\begin{figure}[h]
    \centering
    \includegraphics[width=\linewidth]{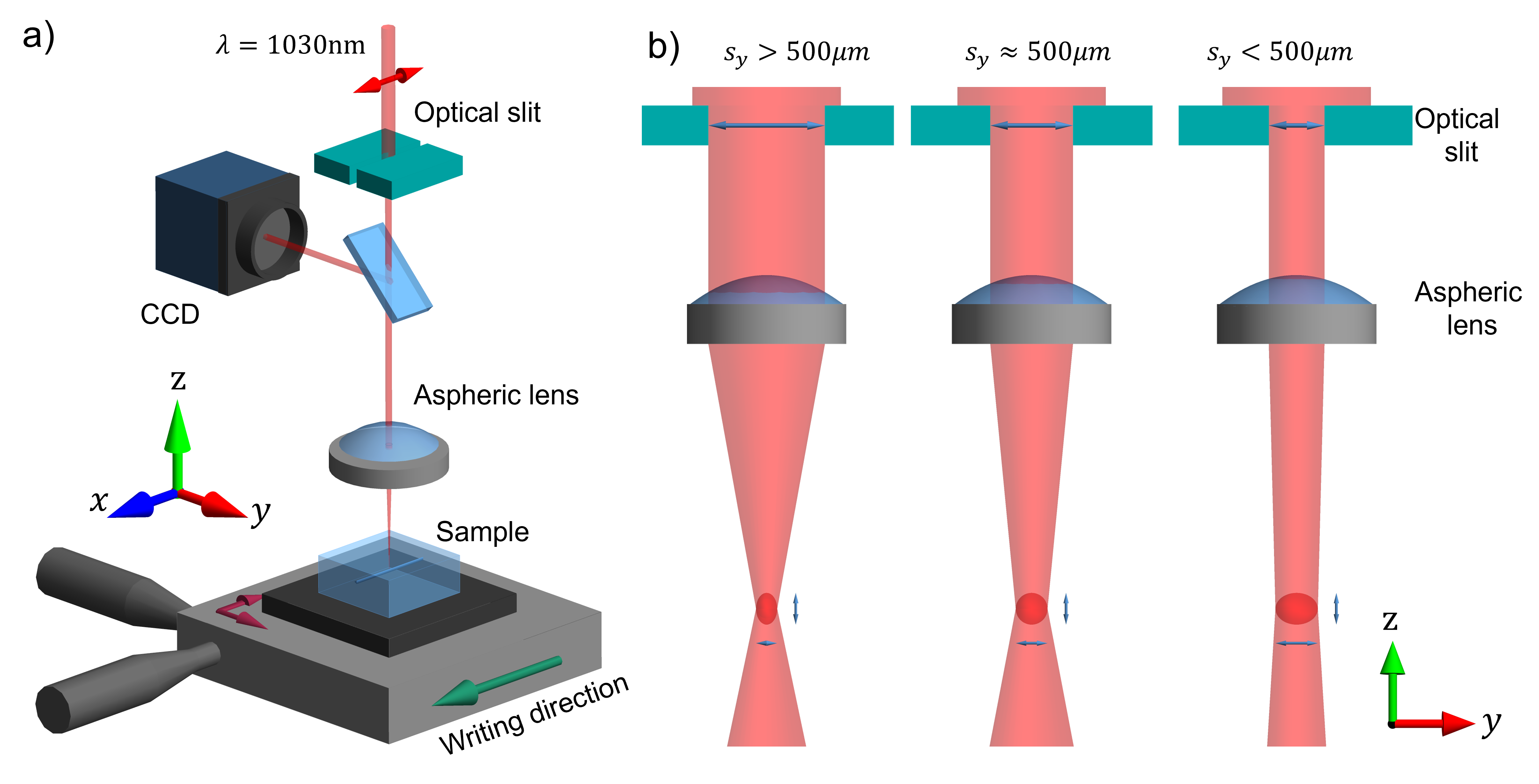}
    \caption{\textbf{Waveguide-inscription setup and focal-volume shaping.}
\textbf{(a)} Experimental arrangement used for femtosecond-laser
inscription. The writing beam passes through an optical slit of width
$s_y$, which truncates the beam along the $y$ direction, and is then
focused into the fused-silica sample using an aspheric lens
($f=4.5~\mathrm{mm}$, $\mathrm{NA}=0.40$). A borosilicate microscope
slide positioned at $45^\circ$ redirects light back-reflected from the
sample surface toward a CCD camera for alignment. The sample is
translated along the $x$ direction during inscription.
\textbf{(b)} Schematic effect of the slit width on the focal intensity
distribution in the $yz$ plane. Decreasing $s_y$
increases diffraction along $y$, broadening the corresponding focal
dimension relative to the axial dimension.   }
    \label{Writing and Details}
\end{figure}

\section{Methods and Materials for Waveguide Fabrication}
\label{sec:Methods}

\subsection{Femtosecond-Laser Writing Setup }
\label{subsec:Optical Setup}

% First, we described the optical setup
The experimental setup used to write the waveguides is shown in Fig.~\ref{Writing and Details}(a). The waveguides were fabricated using a Pharos Light Conversion Yb:KGW tunable femtosecond laser operating at a central wavelength of 1030 nm. The nominal pulse duration and repetition rate were set to 200 fs and 100 kHz, respectively. The pulse energy incident on the sample was controlled by a half-wave plate (HWP) followed by a polarizing beam-splitter (PBS). We determined the pulse energies from power-meter measurements (UP19K-15S-H5-D0, Gentec-EO) with the sample removed and the detector slightly above the focal plane. The corresponding pulse energies were obtained by dividing the measured power by the laser repetition rate (100 kHz), thus accounting for all optical losses preceding the sample.\\ The writing beam had an approximately Gaussian  transverse intensity profile with a $1/e^2$  intensity radius of $w_\text{in}=1.65$ mm and was linearly polarized along the $x$ direction, parallel to the waveguide-writing direction. The beam passed through an optical slit of width $s_y$, which truncated the beam along the $y$ direction, perpendicular to the writing direction. The role of the slit in modifying the intensity distribution on the focal plane is discussed in the next section. A borosilicate microscope slide of thickness $d_m=1$ mm was positioned at a 45$^\circ$ angle with respect to the optical axis, between the slit and the focusing lens. The slide redirected light back-reflected from the sample toward a CCD camera to accurately determine when the sample surface was at the focal distance. 

After passing through the slit, the laser beam was focused inside the fused silica sample using an aspheric lens (C350TMD-B, Thorlabs) with an effective focal length of $f=4.5$ mm, a clear aperture diameter of 3.7 mm, a numerical aperture NA$=0.40$. The sample was translated along the $x$ direction at a constant speed of $v=2$ mm/s. At a repetition rate of 100 kHz, this corresponds to a pulse-to-pulse distance of 20 nm. Using scalar paraxial diffraction theory for the Gaussian beam truncated by the slit and lens aperture, and neglecting interface aberrations, we estimate a focal intensity full width at half maximum of approximately 1.33 µm along the writing direction. At this scan speed and repetition rate, approximately 67 pulses are delivered as the sample translates across this distance. The sample distance was adjusted so that the waveguides were inscribed at a depth of $d=200\mu$m below the top surface. The buried waveguides reduce surface-related effects on the material modification. Adjacent waveguides were separated by a center-to-center distance in the $y$ direction of $\Delta=50 \mu$m to suppress evanescent coupling during subsequent optical characterization.

\subsection{Focal-Volume Shaping}

Controlling the transverse dimensions of laser-written waveguides is desirable for efficient mode matching to optical fibers and for reducing polarization-dependent guiding. In femtosecond-laser writing, the geometry of the laser-induced modification depends on the focal intensity distribution and the nonlinear response of the material. For a Gaussian beam, the dimensions of this focal volume are determined by the focal beam waist $w_j$, defined as the $1/e^2$ intensity radius, where $j\in\{x,y\}$ denotes the two transverse directions, and by the Rayleigh range $z_{R,j}=n\pi w_j^2/\lambda$ along the optical axis, where $\lambda$ is the central wavelength in vacuum and $n$ is the refractive index of fused silica. Since the axial extent of the focal intensity distribution is generally larger than its transverse dimensions, translating the sample along the writing direction $x$ can produce a laser-modified region elongated along $z$.

\begin{figure}[h]
    \centering
    \includegraphics[width=\linewidth]{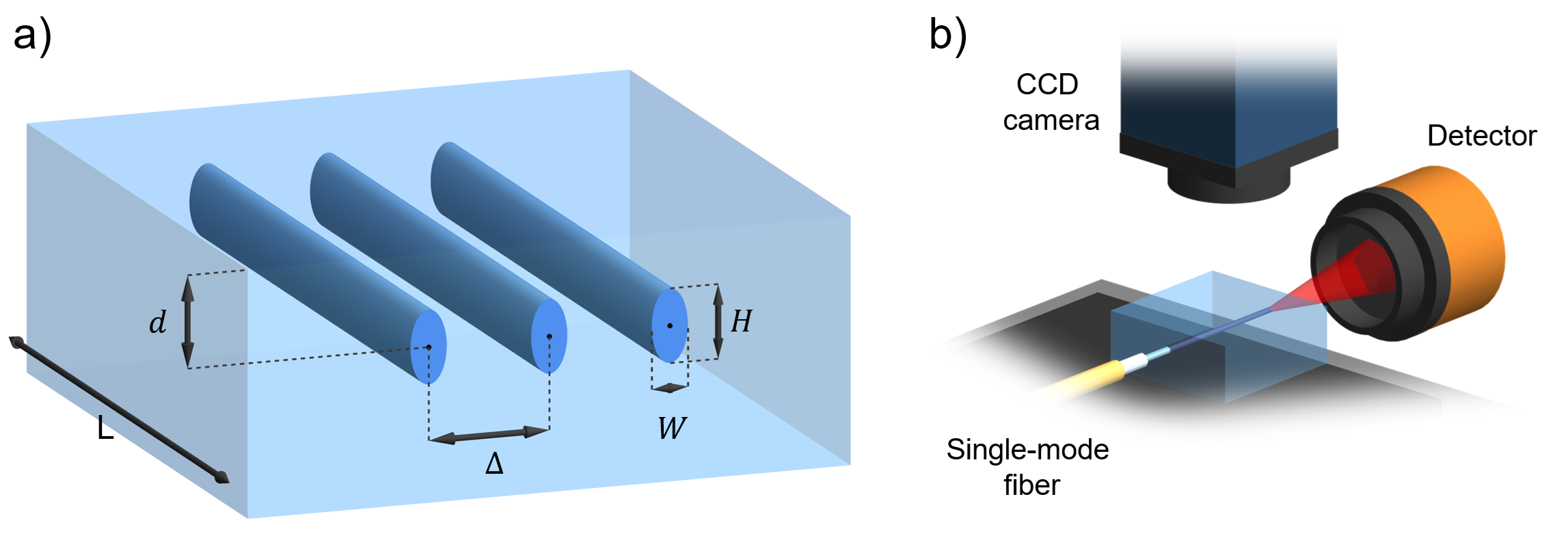}
    \caption{\textbf{Waveguide geometry and optical-characterization
arrangement.}
\textbf{(a)} Schematic of two adjacent waveguides written along the
$x$ direction at a depth $d$ below the top surface of the fused-silica
sample and separated by a center-to-center distance $\Delta$.
The transverse dimensions of the laser-modified region are denoted by
$W$ along $y$ and $H$ along $z$. \textbf{(b)} Optical-characterization setup. Light from a single-mode
fiber is butt-coupled to the waveguide input facet. A CCD camera
positioned above the sample records the top-view scattered-light
distribution in the $xy$ plane, while the light emitted from the output
facet is directed to an optical power meter for output-power measurements.  }
    \label{Fig:Sample&Measure}
\end{figure}

To compensate for this elongation, the incident writing beam was truncated along the $y$ direction using an optical slit of width $s_y$ positioned before the focusing lens~\cite{SlitBeamShaping}. The reduced transverse extent of the beam incident on the focusing lens broadens the corresponding focal distribution along $y$ through diffraction. For the slit-width estimate, the truncated beam is approximated by an elliptical Gaussian beam, and aberrations introduced by the air--silica interface are neglected. For sufficiently narrow slits, $z_{R,y}\gg z_{R,x}$, such that the axial extent of the focal volume is predominantly governed by $z_{R,x}$. Following the beam-shaping prescription in \cite{SlitBeamShaping}, the slit width required to compensate for the axial elongation can be estimated as~
\begin{equation}
    s_y = \frac{2w_\text{eff}\,\text{NA}}{n}\sqrt{\frac{\ln{2}}{3}},
    \label{eq:beam shaping}
\end{equation}
where NA is the numerical aperture of the focusing lens, and $w_\text{eff}$ is the effective incident beam radius. Along the writing direction, the incident beam diameter (3.3 mm) is comparable to the clear aperture diameter (3.7 mm). We therefore use the clear aperture radius of 1.85 mm as an approximation for the effective incident beam radius. For $n=1.45$, Eq.~(\ref{eq:beam shaping}) gives a slit width of approximately $490~\mu$m, consistent with the value of $s_y=500~\mu$m used during inscription. A schematic of the resulting waveguide geometry, including the inscription depth $d$, waveguide separation $\Delta$, and transverse dimensions $H$ and $W$, along $z$ and $y$, respectively, is shown in Fig.~\ref{Fig:Sample&Measure}(a).

\subsection{Waveguide Fabrication and Measurement Procedures }

The waveguides were inscribed in fused-silica plates supplied by Global Optics UK, with a refractive index of $n=1.45$ at $\lambda=1 \mu$m~\cite{GlobalOpticsFusedSilica}. The plates had an initial length of $L=1$ cm, and all faces were supplied polished to optical quality. To identify the range of writing parameters that produced continuous guiding structures, a series of waveguides were inscribed using pulse energies from 1.3 to 1.8 $\mu$J. For each inscription, the focal volume was initially positioned outside the sample and subsequently entered the material through the $yz$ input facet as the sample was translated along the writing direction, finally leaving the $yz$ output facet. At the facets, the writing beam is half inside and half outside the sample, thereby altering the shape and size of the
focal volume. We observed that, in turn, the laser-modified regions near the input and output facets exhibited tapered or discontinuous sections. Two sample sets were subsequently used for optical characterization. For the samples used for output-intensity characterization, approximately 100 $\mu$m of material was removed from each end, and the resulting input and output facets were polished using a fluid-jet process to obtain optical-quality surfaces with nanometer-scale roughness. To assess the dependence of the output-intensity distribution on propagation length, selected $L=1$ cm samples were subsequently diced to approximately $L=0.5$ cm, and the newly exposed facets were polished before the measurements were repeated. The material removal, dicing, and facet polishing were performed by LightMachinery Inc. A separate sample used for the time-resolved measurements retained its as-written tapered regions at the facets.

 The fabricated structures were examined using a white-light transmission microscope through the input and output facets of the waveguides, and from the top surface of the sample, corresponding to the $yz$ and $xy$ planes, respectively. These measurements were used to assess the continuity and transverse dimensions of the laser-induced modification and to identify visible material damage. The post-fabrication optical response was characterized using the setup shown in Fig.~\ref{Fig:Sample&Measure}(b).  Light from a He--Ne laser (HNLS008L, Thorlabs) operating at $\lambda=632.8$ nm with a nominal output power of 0.8 mW was delivered through a single-mode fiber (SM600, Thorlabs) butt-coupled directly to the waveguide  input facet. The fiber has a cutoff wavelength between 500 and 600 nm and a nominal mode-field diameter of $4.3~\mu$m at 633 nm. This wavelength was chosen because appreciable scattering from FLM waveguides in fused silica has previously been reported at 632.8 nm~\cite{Yb:KGWLossy}. A monochrome CCD camera (EO-5012M, Edmund Optics) positioned above the sample recorded the scattered light in the $xy$ plane, while the power emitted from the output facet was measured simultaneously using an optical power meter (S121C, Thorlabs). A sample was monitored for 504 hours (21 days), with top-view scattered-light images and output-power measurements acquired every 30 min. The camera exposure and gain were kept constant throughout the monitoring period. For each top-view image, the background was estimated from a region adjacent to the waveguide and subtracted from the recorded signal. The longitudinal scattering profile was obtained by averaging the background-corrected signal over a narrow transverse region centred on the waveguide axis. 

\section{Results and Discussion}

\subsection{Pulse-Energy Regimes for Waveguide Formation }
\label{sec:pulse-energy} 
\begin{figure}[h]
    \centering
    \includegraphics[width=\linewidth]{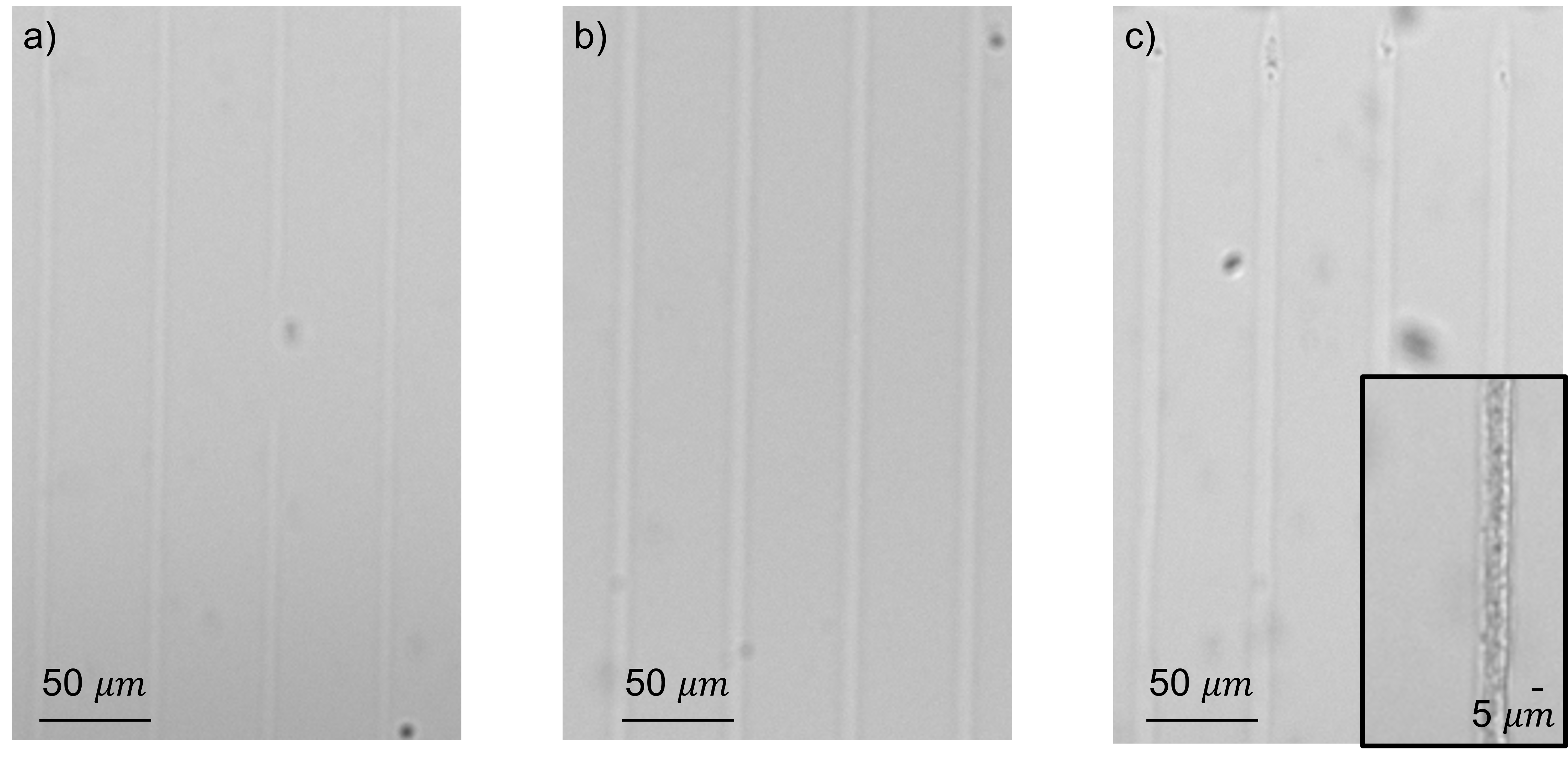}
    \caption{Representative white-light transmission images of laser-written structures below, within, and above the viable pulse-energy window. All structures were written at a scan speed of 2 mm/s and a repetition rate of 100 kHz. The images are top views in the $xy$ plane, with the waveguides illuminated from above by white light. (a) Below the viable window. The third waveguide exhibits a discontinuous structure and was written at $E\approx1.5~\mu\mathrm{J}$. (b) Within the viable window. Continuous structures written at $E\approx 1.65~\mu\mathrm{J}$. (c) Above the viable window. Structure written above the damage threshold, showing localized ablation near the entrance region. The inset provides a magnified view of the indicated region.}
    \label{fig:WGtexture}
\end{figure}

Representative white-light transmission micrographs of structures fabricated across the investigated pulse-energy range are shown in Fig.~\ref{fig:WGtexture}. At pulse energies below approximately $1.4~\mu\mathrm{J}$, the laser-induced modifications exhibited weak contrast relative to the surrounding bulk and contained numerous discontinuities. As the pulse energy was increased into the $1.5$-$1.6~\mu\mathrm{J}$ range, the modifications became more clearly defined and the frequency of discontinuities decreased, although isolated discontinuous regions remained [Fig.~\ref{fig:WGtexture}(a)]. A viable fabrication regime was identified between $1.60$ and $1.69~\mu\mathrm{J}$, within which the laser-induced modifications formed well-defined, continuous waveguides [Fig.~\ref{fig:WGtexture}(b)]. For pulse energies above approximately $1.7~\mu\mathrm{J}$, localized regions of ablation and pronounced morphological irregularities were observed along the written structures, marking the onset of material damage [Fig.~\ref{fig:WGtexture}(c)].

\

\subsection{Post-Fabrication Evolution of Scattered Light }
\label{sec:postfabrication} 
%%%% Discussion of sample times scattering in position figure
In femtosecond laser-written waveguides, index inhomogeneities and structural defects introduced during inscription scatter a fraction of the guided mode out of the waveguide. If the inhomogeneities are uniform in density and type along $x$, then variations along $x$ in the top-view scattered-light signal should reflect the guided-power distribution along the propagation direction, $x$. Localized defects, including cracks, voids, and ablation-induced microstructures, produce additional bright spots, i.e., localized scattering, and can therefore be identified as nonuniform features in the recorded images.

\begin{figure}[H]
    \centering
    \includegraphics[width=0.9\linewidth]{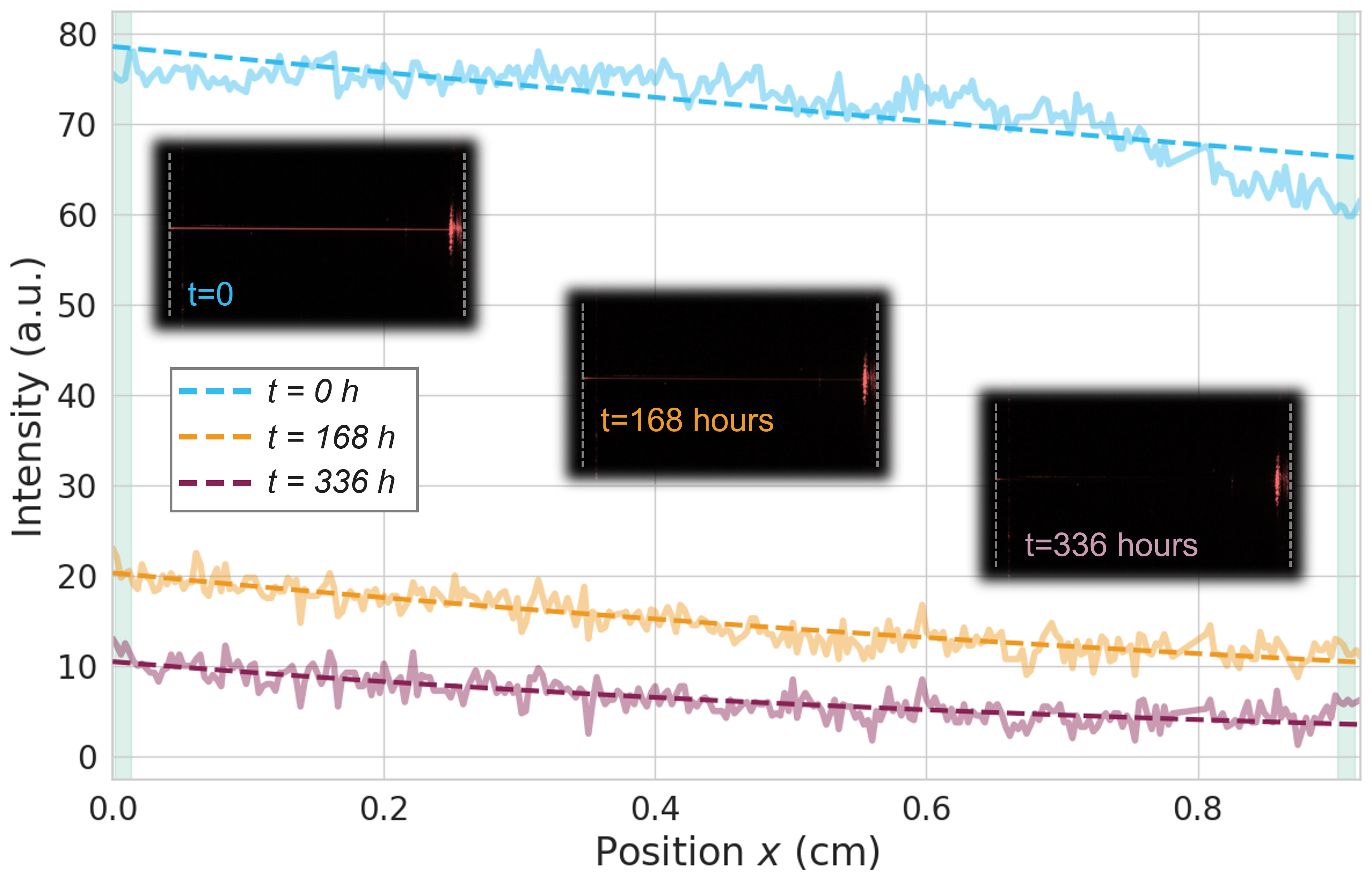}
    \caption{\textbf{The intensity distribution along the waveguide as it ages.} Background-subtracted scattering profiles at 0, 168, and 336 hours after fabrication, accompanied by the corresponding top-view images. The vertical dashed light gray lines in the inset images indicate the positions of the input and output facets of the waveguide. The solid curves represent the measured profiles, while the dashed curves correspond to exponential fits over the interval $0\leq x\leq0.92~\mathrm{cm}$. The excluded region was linearly interpolated for visualization. The green shaded regions indicate the averaging windows used to calculate $S_\text{in}(t)$ and $S_\text{out}(t)$. The detected scattering intensity decreases as the waveguide ages, with the longitudinal profile at 168 hours more closely resembling an exponential decay than the initial profile. Enhanced scattering is observed at all three measurement times near the tapered output termination, which was not removed in this sample. All inset images are displayed using
the same intensity scale.}
    \label{Three Scat}
\end{figure}

\begin{figure}[H]
    \centering
    \includegraphics[width=\linewidth]{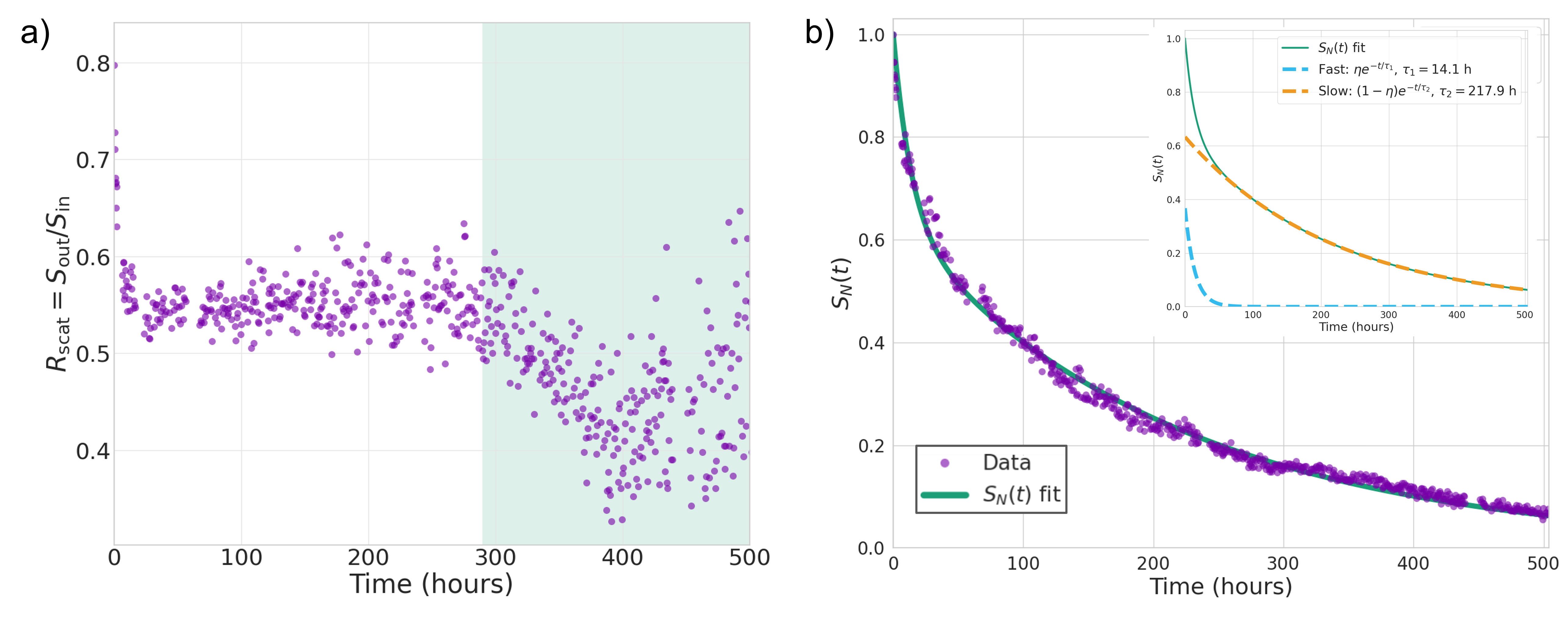}
    \caption{\textbf{Temporal evolution of the detected scattering
response. (a)} Output-to-input scattering
ratio $R_{\mathrm{scat}}=S_{\mathrm{out}}/S_{\mathrm{in}}$ as a
function of post-fabrication time. The shaded region indicates the
low-signal-to-noise regime, in which the scattered-light signal
approaches the camera-background level and the extracted ratio becomes
increasingly sensitive to residual background fluctuations. \textbf{(b)} Normalized input-side scattering signal 
$S_N(t)$ with the double-exponential fit (solid line); the inset shows the fast and slow components of the fit.}
    \label{Fig:Output}
\end{figure}

Fig.~\ref{Three Scat} shows the background-subtracted scattering-intensity distributions extracted along the propagation direction at $t=0$, $168$, and $336$ hours after fabrication, corresponding to 0, 7, and 14~days. Here, $t=0$ corresponds to the earliest measurement acquired following fabrication. The associated top-view scattering images are shown as insets. At all three measurement times, the scattering signal is longitudinally nonuniform and decreases along the propagation direction, as one would expect from a uniform loss along the waveguide. The longitudinal profiles were fitted to single exponentials with free amplitude and decay coefficients, excluding a localized scattering feature near the output side. To quantify this longitudinal variation, we defined the output-to-input ratio as
\begin{equation}
    R_\text{scat}(t)=\frac{S_\text{out}(t)}{S_\text{in}(t)}
\end{equation}
where $S_\text{in}(t)$ and $S_\text{out}(t)$ are the average background-subtracted signals evaluated over two fixed longitudinal regions, each approximately $125\mu$m in length, located near the input and output sides of the uniform waveguide section, respectively. These quantities were obtained directly from the measured profiles, independently of the exponential fits. The corresponding ratio, $R_\text{scat}\approx 0.80$, indicates a relatively high output-to-input scattering ratio, corresponding to a modest reduction in the detected scattering signal along the waveguide. However, the measured profile shows substantial deviations from a single-exponential dependence. After 168 hours, the scattering signal, spatially averaged along the longitudinal profile excluding the masked region, decreases to approximately 21\% of its value at $t=0$. The longitudinal profile is more closely described by the exponential model, with a measured scattering ratio of $R_\text{scat}\approx 0.58$. After 336 hours, the spatially averaged signal decreases further to approximately 9\% of its initial value, while the corresponding ratio remains similar, with $R_\text{scat}\approx0.50$. The complete temporal evolution of $R_\text{scat}$ is shown in Fig.~\ref{Fig:Output}(a). Following an initial decrease during the first 17 hours, the scattering ratio remained centred around 0.55 until approximately 290 hours. Beyond this period, the mean ratio decreased to 0.475, accompanied by an increase in its standard deviation from 0.024 to 0.073. As the scattering signal diminished, both $S_\text{in}(t)$ and $S_\text{out}(t)$ became increasingly sensitive to residual background fluctuations, which may contribute to the observed increase in variability.

As shown in Fig.~\ref{Fig:Output}(b), the normalized input-side scattering signal $S_N(t)=S_\text{in}(t)/S_\text{in}(0)$ exhibits a rapid initial decrease followed by a slower evolution at longer times. This behaviour was described phenomenologically by the double-exponential model 
\begin{equation}
     S_N(t) = \eta e^{-t/\tau_1} + (1-\eta) e^{-t/\tau_2},
      \label{eq:double exponential}
\end{equation}
where $\tau_1$ and $\tau_2$ are the characteristic timescales of the fast and slow components, respectively, and $\eta$ is the relative amplitude of the fast component. Using unweighted nonlinear least square to fit the decay over the 21-day monitoring period, we obtained $\tau_1=(14.1\pm0.5)~\mathrm{h}$, $\tau_2=(217.9\pm1.6)~\mathrm{h}$, and $\eta=0.367\pm0.004$, with the uncertainties corresponding to the formal standard errors of the fit. Compared with a single exponential, this model reduces the root-mean-square residual by approximately 77\%. These parameters provide a heuristic description of the measured temporal response and do not independently establish two distinct microscopic relaxation mechanisms.
Femtosecond-laser modification of fused silica can involve several contributions, including defect formation, residual stress, structural densification, and refractive-index inhomogeneity \cite{Zoubir2006,Bhardwaj2004,Ponader2008,Champion2012}. These contributions may affect the magnitude and longitudinal distribution of the scattered-light signal over different timescales. The measured evolution is therefore consistent with post-fabrication relaxation or redistribution of laser-induced defects and scattering centers \cite{scattering_center_diffusion}, although the present measurements do not uniquely identify the underlying microscopic process.

\subsection{Temporal Evolution of the Output Power} 

\begin{figure}[h]
    \centering
    \includegraphics[width=0.9\linewidth]{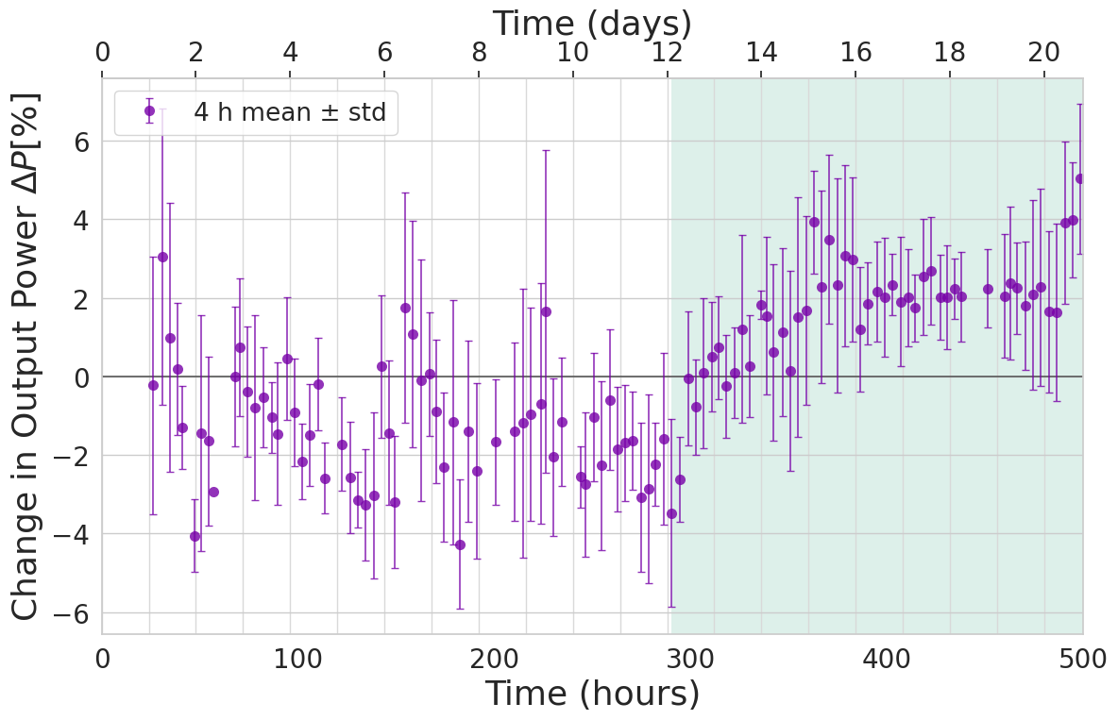}
    
   \caption{\textbf{Temporal evolution of the output power.}  Relative change in output power, $\Delta P$, as a function of post-fabrication time. Points are 4 hour  averages and error bars show the standard deviation within each window. The shaded region indicates the late-time regime ($t\geq290~\mathrm{h}$), during which the scattering ratio exhibits increased variability. Despite the substantial decrease in the detected top-view scattering signal, the output power varied  by only a few percent throughout the monitoring period.}
    \label{Norm Output Change}
\end{figure}

A reduction in scattering losses is expected to increase the power reaching the waveguide output facet, provided that the coupling conditions and other loss mechanisms remain unchanged. To determine whether the observed decrease in the top-view scattering signal was accompanied by such an increase, we measured the output power of the waveguide over the same period. The relative change in output power was calculated with respect to the mean output power measured during the first two hours as 
\begin{equation}
    \Delta P(t)= \frac{P(t)-P_0}{P_0},
\end{equation}
where we have defined $P(t)$ as the optical power measured at the output facet at time $t>0$, and
$P_0=21.32~\mu\mathrm{W}$ is the mean output power during the first 2 hours after $t=0$.  As shown in Fig.~\ref{Norm Output Change}, the measured output power varied by a few percent during the monitoring period until the late-time regime, when it increased. The detected top-view scattering signal decreased by more than 90\%, whereas the output power changed by only a few percent. These measurements suggest that the observed decrease in the scattering signal cannot be attributed solely to fluctuations in the He–Ne laser power or a reduction in guided power, assuming stable input coupling and other loss mechanisms.

However, since the camera collects light scattered within a limited solid angle, these measurements cannot distinguish between a reduction in the total scattered power and a redistribution of scattered light outside the camera acceptance. Beyond approximately 290 hours, the scattering measurements enter the late-time regime discussed above. In this regime, quantities extracted from the scattering profiles become increasingly sensitive to residual background fluctuations, while the direct output-power measurement remains a separate reference for the long-time optical response of the written waveguide.

%%%%%%%%%%%%%%%%%  Conclusion  %%%%%%%%%%%%%%%%%%%%%%%%%%%

\section{Conclusion}
 We investigated the post-fabrication evolution of the optical properties of waveguides inscribed in fused silica using 1030-nm femtosecond laser pulses. By simultaneously monitoring the light scattered along the waveguide and the optical power emitted from its output facet over 21 days, we observed a substantial reduction in the magnitude of the detected scattering signal, accompanied by changes in its longitudinal distribution. The temporal decay of the scattering signal near the input facet was well described by a double-exponential model, with characteristic timescales of $(14.1\pm0.5)~\mathrm{h}$ and $(217.9\pm1.6)~\mathrm{h}$.

Despite a reduction of more than 90\% in the detected scattering signal, the optical power measured at the output facet varied by only a few percent throughout the monitoring period. This suggests that the post-fabrication evolution of the scattering properties of the laser-modified material has a limited impact on the overall transmission of the waveguide. Furthermore, the changes observed in the longitudinal scattering profiles highlight the importance of accounting for the time elapsed since fabrication when estimating propagation losses from scattered-light measurements. Our results demonstrate that waveguides inscribed in fused silica using 1030 nm femtosecond laser pulses can maintain relatively stable transmission over several weeks, even as their scattering properties continue to evolve.

\begin{backmatter}
\bmsection{Funding}
Canada First Research Excellence Fund; Natural Sciences and Engineering Research Council of Canada
(NSERC), RGPIN-2026-06045; Canada Excellence Research Chairs, Government of Canada; National
Research Council Canada.

\bmsection{Acknowledgment}
The authors would like to thank Cedric Bohémier for his contributions during the early stages of the experiment. This research was undertaken thanks to funding from the Natural Sciences and Engineering Research Council of Canada (NSERC), the Canada Research Chairs Program, and the Canada First Excellence Research Fund.

\bmsection{Disclosures}
The authors declare no conflicts of interest.

\bmsection{Data}
Data underlying the results presented in this paper are not publicly available at this time but may be obtained from the authors upon reasonable request.

\end{backmatter}
%%%%%%%%%%%%%%%%%%%%%%% References %%%%%%%%%%%%%%%%%%%%%%%%%
%%%%%%%%%% If using BibTeX:

\bibliography{biblio}

\end{document}